# Accepted Manuscript

*This manuscript is the Accepted Manuscript (Author Accepted Version) of the following published article:*

**Mohammadreza Lotfalian, Mitra Athari Allaf, and Masoud Mansouri**

*“Multilateral Evaluation of the Effects of Utilizing Thorium Oxide in the Bushehr VVER-1000 Reactor”*

*The final Version of Record is available from the publisher at:*
https://doi.org/10.1515/kern-2024-0005

**Please cite the published Version of Record whenever Possible.**

# Multilateral Evaluation of the Effects of Utilizing Thorium Oxide in the Bushehr VVER-1000 Reactor

Mohammadreza Lotfalian, Mitra Athari Allaf*, Masoud Mansouri
Department of Nuclear Engineering, Science and Research Branch, Islamic Azad University, Tehran, Iran

**Abstract:** The use of thorium oxide in thermal reactors is currently being explored due to its promising outcomes. One primary concern is how to reduce the pollution of core components and nuclear waste. The inclusion of $^{232}Th$ in the reactor leads to the production of $^{233}U$ and decreases the formation of minor actinides. On the other hand, $^{238}U$ increases the production of $^{239}Pu$, a toxic and strategically significant isotope, along with minor actinides. Therefore, the potential of thorium to reduce the production of $^{239}Pu$, one of the most harmful isotopes, can be assessed in the Bushehr VVER-1000 reactor.

This study involved replacing some uranium in the Bushehr VVER-1000 reactor with $^{232}Th$. The research focused on examining the environmental impact of nuclear waste, including activity, chain reactions, and isotope levels, over a two-year period. The impact of the new fuel substitution was evaluated in the Bushehr reactor, which has a power of 3000 MWth, in three scenarios: thorium addition to 1.6% enriched assemblies, thorium addition to 2.4% enriched assemblies, and thorium addition to 3.6% enriched assemblies. These changes were analyzed in terms of nuclear waste contamination, plutonium production, fuel burn-up, and conversion ratio, and compared to the reactor using $UO_2$ fuel. The simulation was conducted using the MCNPX 2.6.0 computational code and heterogeneous geometry.

The results indicate that nuclear waste pollution decreased when thorium was added to the 1.6% and 2.4% enriched assemblies, but increased when added to the 3.6% assemblies. Additionally, fuel burn-up increased with the addition of thorium in the 1.6% and 2.4% assemblies, but decreased in the 3.6% assemblies. However, the conversion ratio increased in all cases. The fuel temperature coefficient (FTC), moderator temperature coefficient (MTC), and void coefficient (VC) were calculated and evaluated.

**Keywords:** Thorium Oxide, Nuclear Waste, Fuel Burn-up, Conversion Ratio

## 1. Introduction

At the end of the operational cycle of a Pressurized Water Reactor (PWR), there is residual fuel, as well as both fissile and non-fissile actinides that are generated during the reactor's operation. Although classified as nuclear waste, these materials can be processed for various applications.

When considering the management of nuclear waste, it is preferable for the waste to have a lower concentration of the $^{239}Pu$ isotope. The most significant change in the composition of atomic waste is the decrease in the production of $^{239}Pu$ and the increase in the production of $^{233}U$. It is important to note that the decay energy, and subsequently the energy of the particles emitted from $^{239}Pu$, is higher than that of $^{233}U$. This makes $^{239}Pu$ more hazardous, despite its toxicity and strategic importance. High-energy particles pose a greater risk from a health physics perspective. Therefore, it is essential to anticipate and evaluate the activity and quantity of isotopes in atomic waste during any modification in reactor state. By incorporating thorium into the reactor fuel, it is possible to increase the neutron reactions with $^{232}Th$ instead of $^{238}U$. The absorption cross section of thorium in the thermal spectrum is higher than that of $^{238}U$. However, the half-life of isotopes that result in the production of $^{239}Pu$ is shorter than the half-life of isotopes that lead to the production of $^{233}U$. Nonetheless, these fissile isotopes are also consumed during reactor operation.

Increasing fuel burn-up can extend the operating cycle and reduce long-term nuclear waste generation. Utilizing thorium in reactors is expected to increase burn-up and conversion ratio. In the event of potential accidents, the radioactive contamination of core compounds is directly linked to the source term risks caused by an accident, resulting in the dispersion of radioactive materials. The objective of this research is to evaluate these parameters in various scenarios when thorium is used in the PWR core. This assessment will examine nuclear waste pollution, fuel burn-up, and conversion ratio by replacing $UO_2$ fuel with MOX uranium-thorium fuel. Numerous research studies have been conducted on this topic.

A recent study has investigated the potential of utilizing thorium-based fuels as a replacement for the APR-1400 advanced power reactor. The study assessed the neutronic performance of different proposed thorium-based fuel types, such as $(_{0.944}Th,U)O_2$, $(_{0.955}Th,^{233}U)O_2$, and $(_{0.934}Th,rgPu)O_2$ using MCNPX 2.7E. Various burn-up parameters, such as the infinity multiplication factor ($k_{eff}$), initial heavy metal concentration, minor actinide concentration, and fission product concentration, were analyzed over a 1500-day period of effective full power, for different thorium-based fuels. Results indicated that the $(_{0.955}Th,^{233}U)O_2$ fuel exhibited the highest excess reactivity among the fuels studied, while the $(_{0.934}Th,rgPu)O_2$ fuel had the lowest excess reactivity value. Furthermore, the fuel temperature coefficient (FTC) and moderator temperature coefficient (MTC) were also assessed. The evaluation of the neutronic outcomes supports the feasibility of using the proposed thorium-based fuel types as a substitute for $UO_2$. The safety parameter values obtained were considered satisfactory, demonstrating superior power distribution within the fuel assembly compared to $UO_2$ (Abdelghafar Galahom et al., 2024).

A comprehensive investigation was conducted to provide the nuclear operator with a thorough understanding of the feasibility of using thorium-based fuel types in operating a CANDU reactor. The study examined separate fuel cycles for thorium mixed with $^{235}U$, $^{233}U$, and rgPu, and compared their findings to the traditional $UO_2$ fuel. The primary focus of the inquiry was on key neutronic and safety parameters, including the infinity multiplication factor ($k_{eff}$), neutron generation time ($\Lambda$), breeding ratio, Doppler reactivity coefficient (DRC), effective delayed neutron fraction ($\beta$), and moderator temperature coefficient (MTC) for the various fuel options. To evaluate the environmental impact of rgPu and minor actinides (MAs), their concentrations were analyzed in relation to burn-up for the proposed fuels. The aim was to identify the optimal fuel choice from both a neutronic and economic perspective. Additionally, the study examined various fissile isotopes ($^{235}U$, $^{233}U$, and rgPu) mixed with Th as potential fuels, comparing their performance to the reference fuel ($UO_2$). The investigation results showed that replacing uranium with thorium necessitates a greater amount of fissile isotopes to attain the same initial reactivity as the reference fuel. This information provides valuable insights for the nuclear operator to make informed decisions regarding the use of thorium-based fuel types in CANDU reactors (Abdelghafar Galahom and Ibrahim 2022).

A study was conducted to investigate the potential for increasing the rate of incineration of reactor-grade plutonium (rgPu) in pressurized water reactors (PWRs). The goal was to reduce the production of plutonium isotopes from conventional fuel and improve the burning rate of accumulated plutonium by suggesting the use of $^{232}Th$ as a fertile material. This proposal includes incorporating $^{232}Th$ in both the standard fuel assembly and a proposed Blanket-seed (BS) assembly. The neutronic characteristics of Th-rgPu in both assemblies were analyzed and compared to determine which one is more effective in burning rgPu. The evaluation of Th-rgPu's performance took into account various factors such as the infinite multiplication factor ($K_{eff}$), the amount of rgPu incinerated, reactor safety parameters, important fission products, radioactivity of the spent fuel, and radial power distribution throughout the assembly. The results of the neutronic analysis confirmed that the BS assembly can burn a significant quantity of rgPu while maintaining acceptable neutronic safety parameters. In contrast, the findings indicated that using Th-rgPu in the standard fuel assembly (FAT-2) is ineffective in burning the rgPu, as the FAT-2 only achieved criticality up to 32 GWD/T (Abdelghafar Galahom, 2021).

Researchers conducted an investigation to find a cost-effective method for reducing excess reactivity and extending the fuel cycle duration. They analyzed various fuel types (uranium-based and thorium-based) and configurations (traditional fuel assembly and blanket-Seed assembly (BS)) to determine the most suitable fuel and design. The potential benefits of replacing uranium with thorium and using a blanket-Seed assembly were evaluated from a neutronic perspective. A three-dimensional model of a PWR was developed to simulate the neutronic characteristics of the studied fuel types and designs. The radial thermal neutron flux and radial thermal power distribution within the assembly were analyzed. The impact of the proposed fuel types and design on parameters such as the infinite multiplication factor ($K_{eff}$), breeding fissile concentration, reactor-grade plutonium (rgPu), minor actinides (MAs), conversion ratio (CR), and the concentration of the most radioactive fission products were evaluated and compared to those of standard fuel. The results indicated the economic feasibility of utilizing $^{232}Th$ to manage the initial excess reactivity (Abdelghafar Galahom et al., 2021).

The aim of a study was to assess the effectiveness of the top three fuel types in incinerating minor actinides (MAs) while maintaining acceptable operational conditions. To achieve this, three distinct fuel types, all with the same enrichment level (4.3 wt%), were used in the PWR. The initial fuel type was uranium dioxide ($UO_2$), followed by thorium-uranium dioxide $(Th,U)O_2$ as the second fuel type, and mixed oxide fuel (MOX) as the third fuel type. The impact of introducing 1 wt% of MAs to these fuel types on the infinite multiplication factor ($K_{eff}$), thermal neutron flux, and actinides' concentration was analyzed using MCNPX code version 2.7. Comparing the top three fuel types showed that using $(Th,U)O_2$ as fuel in the PWR results in a reduced production of actinides compared to the other fuel types examined. Reprocessing minor actinides (MAs) in the PWRs offers a compelling solution to reduce the potential radioactive risk associated with spent fuel. Additionally, MAs can be used to control the excess reactivity of the reactor (Abdelghafar Galahom and Iman Sharaf, 2021).

An investigation was conducted to determine the most efficient configuration of the VVER-1200 assembly for optimal use of weapons-grade plutonium (wgPu) using the MCNPX code. The outer surface of the fuel assembly was treated as a reflective surface in the neutron calculations for the five different pitches considered. This ensures no leakage and a multiplication factor dependent solely on the properties of the fuel assembly materials. Neutron calculations were performed with 80,000 neutron histories per cycle and 120 active cycles. Various geometries and configurations of Blanket-Seed (BS) assemblies were analyzed and compared to the standard assembly to enhance the utilization of wgPu. The infinity multiplication factor ($K_{eff}$) was calculated for the five proposed pitches, indicating that using Th-wgPu as fuel in the BS assembly could extend the nuclear fuel life cycle. The concentric rod BS assembly was identified as an effective method to consume a significant amount of wgPu, while the use of $^{232}Th$ as a fertile material could help prevent the production of additional Plutonium isotopes (Abdelghafar Galahom, 2020).

In a research study, the optimal layout of the PWR reactor core at the Bushehr nuclear power plant was optimized using the MCNPX computational code and artificial neural networks. Different layouts were evaluated using the code, and the fuel burn-up and other parameters of the reactor were calculated and fed into artificial neural networks (Afzali et al., 2022).

A recent study has identified nuclear energy as the only practical solution to replace fuels that produce greenhouse gases. The study emphasizes several factors, including the abundance of thorium sources, its potential for conversion into fissile fuel, its safety compared to other fuels, and the higher thermal conductivity of MOX fuels compared to $UO_2$ (Chroneos et al., 2023).

A novel approach has been proposed to address the high costs and limitations associated with traditional methods of managing excessive reactivity in reactors. Instead of using $^{238}U$, the study suggests utilizing $^{232}Th$ as a fertile nuclide in the early stages of fuel utilization. The potential impact of these proposed models has been thoroughly examined across various factors, including the infinite multiplication factor, concentrations of fuel components, reactor-grade plutonium, minor actinides, radial flux of thermal neutrons, and the radial distribution of power. Safety parameters such as control rods worth, Doppler effect, moderator temperature reactivity coefficients, and the effective delayed neutron fraction have also been extensively investigated to determine the most optimal fuel structure (Elazaka et al., 2021).

In a research study on the utilization of thorium in fourth-generation reactors, the primary focus is on the production of uranium-233 and the impact of delayed neutrons. Simplified models of five fuel assemblies from six reactor types were analyzed. The results showed that, despite the lack of compensation for the reduction of the multiplication factor, European Sodium-Cooled Fast Reactor (ESFR) and European Lead-cooled System (ELSY) type reactors are more promising. Additionally, the findings indicate that Sodium-Cooled Fast Reactor (SFR) and Lead-cooled Fast Reactor (LFR) show the most potential for thorium utilization (György and Czifrus, 2016).

Another study examines on the efforts of the US nuclear industry to enhence the economic sustainability of the nuclear fleet. This was achieved by increasing fuel burn-up and subsequently extending the operating cycle of the reactors. Increasing the length of the operating cycle requires improving the quality of the fuel to withstand harsher temperature conditions and extend its duration. The VERA code was used to provide input data for the BISON code, and six important parameters of fuel rod performance in steady-state and LOCA accidents were investigated (Hirschhorn et al., 2023).

Another research study explored the potential of thorium as a future nuclear fuel. The aim was to determine three ranges of fissile fuel enrichment and assess its long-term performance under varying temperature conditions. The MCNPX 2.7 and CINDER 90 integrated codes were used to assess the replacement of uranium with thorium fuel. The $k_{eff}$, moderator temperature coefficient (MTC), and fuel temperature coefficient (FTC) are influenced by the fissile enrichment and fuel temperature. Both coefficients decrease as these factors increase. The total fissile inventory ratio (FIR), as well as the ratios of $^{233}U$/kg-$^{232}Th$ and $^{239}Pu$/kg-$^{238}U$ inventories, showed significant increases with burn-up. It is important to note that the fission-to-irradiation ratio (FIR) and the inventory ratio of $^{233}U$/kg-$^{232}Th$ did not reach conversion equilibrium until the end of burn-up. The high level of fuel utilization demonstrates the benefits of fissile enrichment zoning in a thermal nuclear reactor core, supporting the reliability of the chosen novel three fissile enrichment zones for the thorium-uranium fuel cycle (Uguru et al., 2020).

In a study, researchers examined the $^{232}Th/^{233}U$ cycle in five modes within a VVER-1000 reactor. Specifically, $^{232}Th$ was used as a substitute for $^{238}U$. The study aimed to investigate the changes in fuel burn-up and the presence of important fissile and fissionable actinides. The results demonstrated that adding more fissile isotopes to the fuel led to an improvement in neutronic performance. The utilization of $^{232}Th$-based fuel in the VVER-1000 reactor enables effective control of inventory production, including $^{239}Pu$ (Korkmaz et al., 2014).

A remarkable program was launched at CEA (French Alternative Energies and Atomic Energy Commission) for the multiple recycling of uranium and plutonium from MOX fuel. The goal of this program was to achieve full closure of the nuclear fuel cycle. In this program, the recycling of nuclear waste in both types of LWR and fast reactors was discussed, and solutions were proposed for the fuel recycling of the fourth generation of reactors. In order to propose an ambitious program for the 4th generation plants, several innovative ideas have been suggested for the head-end operations of MOX dissolution. These ideas include the separation of plutonium and uranium through solvent extraction with higher Pu/U ratios, the conversion of these elements into mixed oxides, the fabrication of MOX without the need for powder milling, and the optimization of effluents and waste management (Miguirditchian et al., 2017).

A recent investigation was conducted to explore the potential use of (U, Th)-based accident-tolerant fuels (ATFs), specifically ($_{0.8}UO_2$, $_{0.2}ThO_2$), ($_{0.8}UN$, $_{0.2}ThN$), and ($_{0.8}UC$, $_{0.2}ThC$). The study aimed to assess the overall effectiveness of the proposed fuel materials compared to traditional $UO_2$. The focus was on conducting in-depth neutronic and thermal-hydraulic analyses using the MCNPX code. From a neutronic standpoint, the ATF configurations of ($_{0.8}UO_2$, $_{0.2}ThO_2$) and ($_{0.8}UC$, $_{0.2}ThC$) exhibited enhanced fuel burn-up and longer fuel cycle length compared to ($_{0.8}UN$, $_{0.2}ThN$), which displayed the shortest fuel cycle length and burn-up. In terms of thermal-hydraulics, advanced thermal fluids (ATFs) have demonstrated a higher safety margin against fuel melting because of their elevated thermal conductivity and liquidus temperature. Overall, the findings indicate that the ATF composed of ($_{0.8}UC$, $_{0.2}ThC$) outperforms ($_{0.8}UO_2$, $_{0.2}ThO_2$), ($_{0.8}UN$, $_{0.2}ThN$), and the standard $UO_2$ fuel material in terms of both neutronics and thermal-hydraulics (Mohsen et al., 2024).

A study discusses the issues related to the storage of nuclear waste in the United States. It also addresses the issues and strategies for managing nuclear waste. The research states that by the year 2000, 40,000 tons of nuclear fuel had been consumed in the United States and were stored at approximately 70 sites, awaiting disposal. It is also predicted that by 2035, after 40 years of operation of all nuclear power plants, there will be approximately 85,000 metric tons of nuclear waste (Slovic et al., 1991).

In a study, researchers discussed the environmental effects of the Chernobyl and Fukushima accidents and compared the resulting pollution. Several isotopes were investigated, including cesium-137 and tritium from the hydrogen tritium oxide (HTO) molecule. Furthermore, the activity of crucial isotopes in the context of health physics was examined and assessed in different regions worldwide. It was concluded that the radiation dose rate in the waters of Chernobyl is more than 1000 times higher than the expected rate from the Fukushima discharge (Smith et al., 2023).

In a responsible study, researchers have addressed the issues of nuclear waste containment. While examining physical, chemical, and biological methods, researchers have emphasized the importance of classifying these wastes before disposal to ensure health and safety. Classification and treatment of wastes using physical, chemical, or biological methods are essential to ensure compliance with safety regulations for both humans and the environment. This is crucial if we want to continue utilizing this material for medical research and power generation purposes (Tochaikul et al., 2022).

In the present study, calculations were conducted using the MCNPX 2.6.0 code to build upon previous research conducted by other scholars. The main objective was to assess three scenarios related to the transition from uranium fuel to uranium-thorium fuel. Each scenario involved incorporating thorium into one of three sequentially enriched assemblies, which were analyzed individually.

## 2. Materials and Methods

The research steps are illustrated in Figure (1).

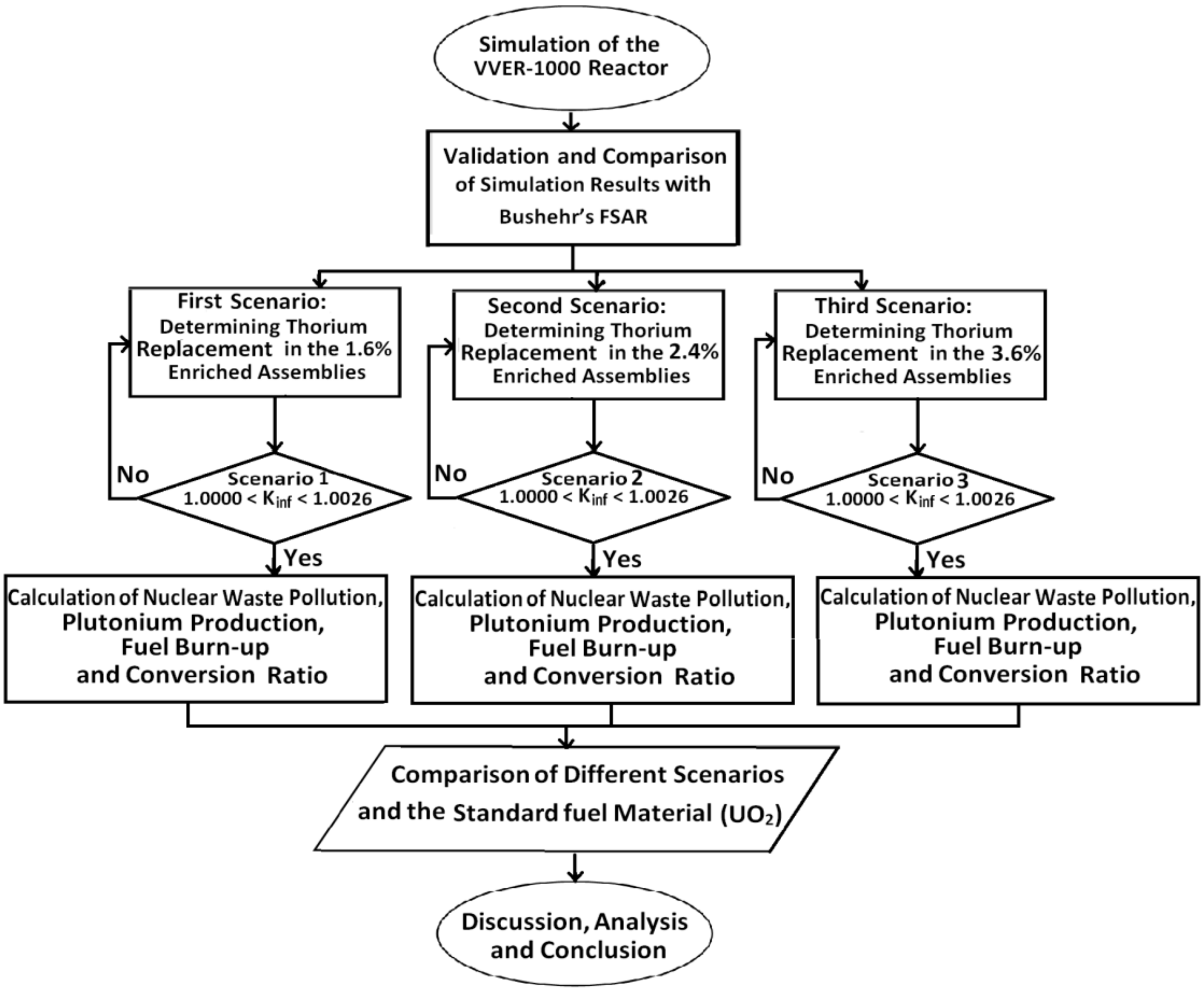

**Figure (1):** Flowchart of the research methodology

This research was conducted in several stages, starting with the simulation of the reactor core. Next, the simulation results were compared and benchmarked against actual observations. Then, the percentage of thorium placement in each scenario was determined, and calculations were performed for each stage. Finally, the results were evaluated and compared.

The initial task is to simulate the reactor core in a heterogeneous manner. The reactor consists of 163 fuel assemblies, each containing 264 fuel rods. These fuel rods are arranged in a hexagonal pattern, with 18 control rods in each assembly. Figures (2) and (3) depict different views of the reactor core, while Figure (4) showcases a fuel assembly. Table (1) presents the dimensions of the reactor core.

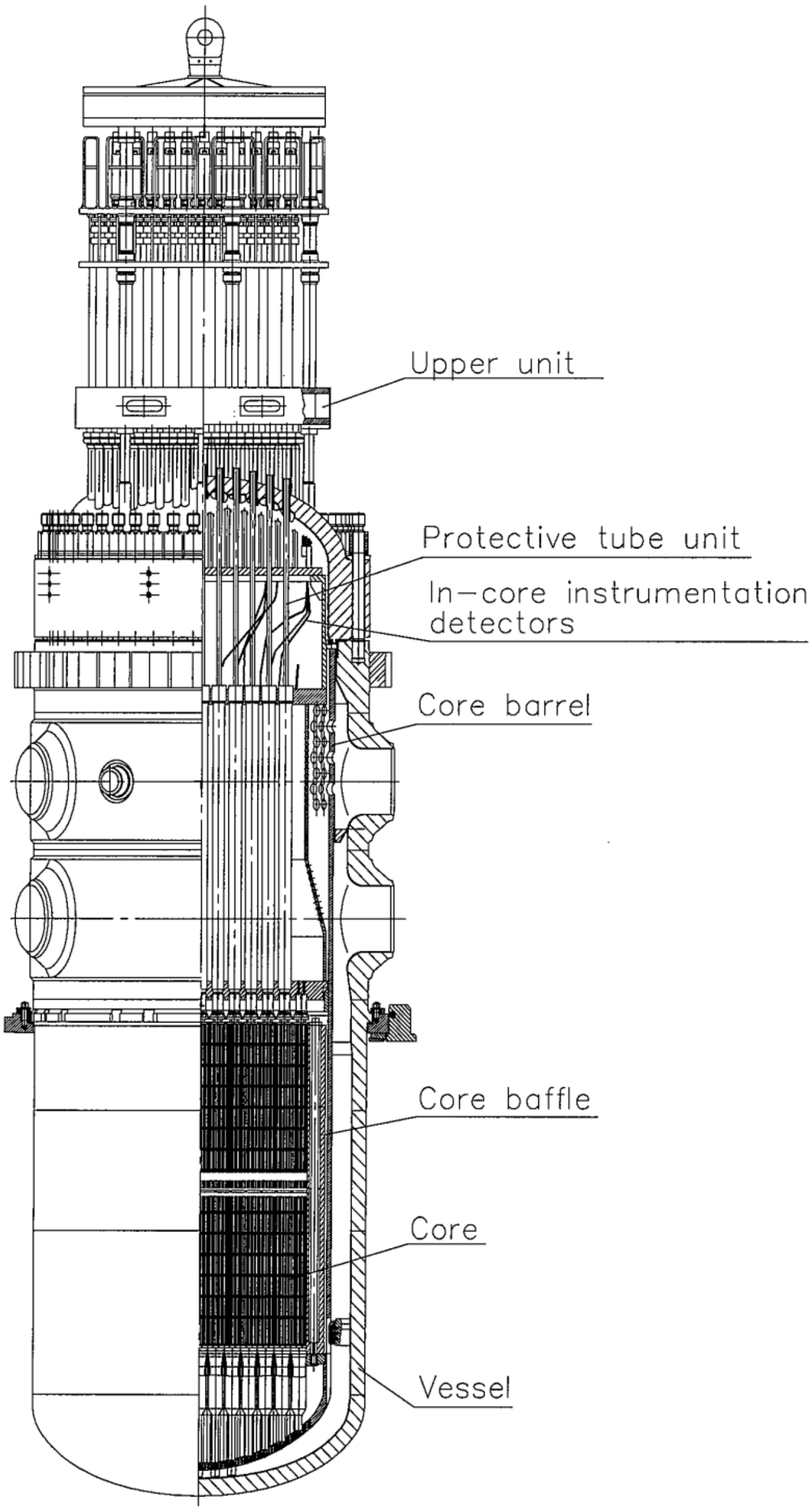

**figure (2):** Scheme of a VVER-1000 reactor

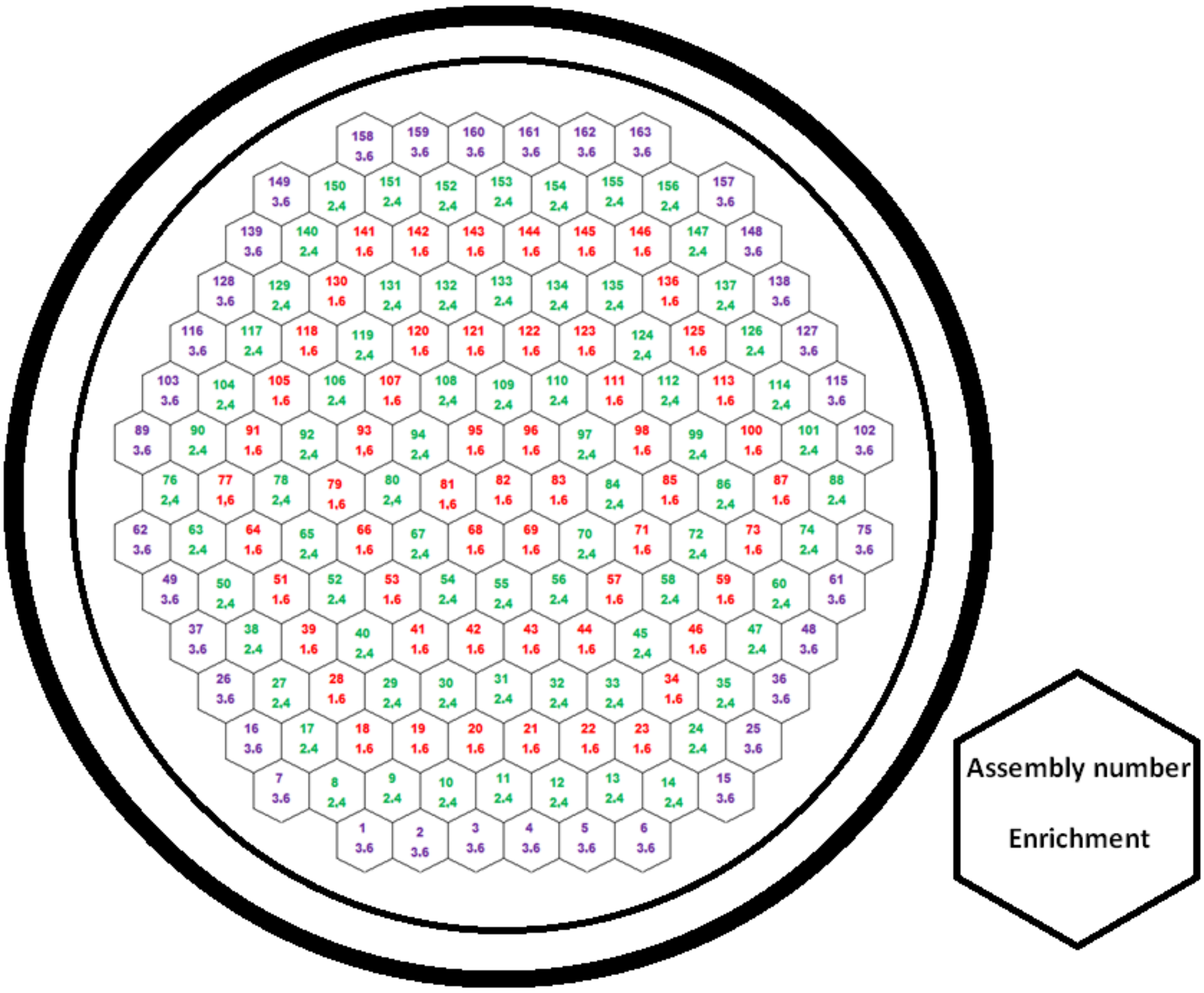

**figure (3):** Cross section of the reactor core

**Table (1):** Description of Basic Parameters of a fuel assembly in the Studied VVER-1000 Reactor (FSAR of Bushehr NPP 2007)

| parameter | Values |
| --- | --- |
| Pellet diameter | 7.56 mm |
| Central void diameter | 1.40 mm |
| Clad diameter(outside) | 9.10 mm |
| Clad wall thickness | 0.69 mm |
| Fuel rod total length | 3837 mm |
| Fuel rod active length(cold state) | 3530 mm |
| Fuel rod active length(hot state) | 3550 mm |
| Fuel rod pitch | 12.75 mm |
| Fuel rod grid | Triangular |
| Number of guide tubes | 18 |
| Guide tube diameter(outside) | 12.60 mm |
| Guide tube diameter(inside) | 11.00 mm |
| Number of fuel pins | 312 |
| Number of water rods/assembly | 1 |
| Water rod diameter(outside) | 11.20 mm |
| Water rod diameter(inside) | 9.60 mm |
| FA Wrench size | 234 mm |
| FA pitch | 236 mm |

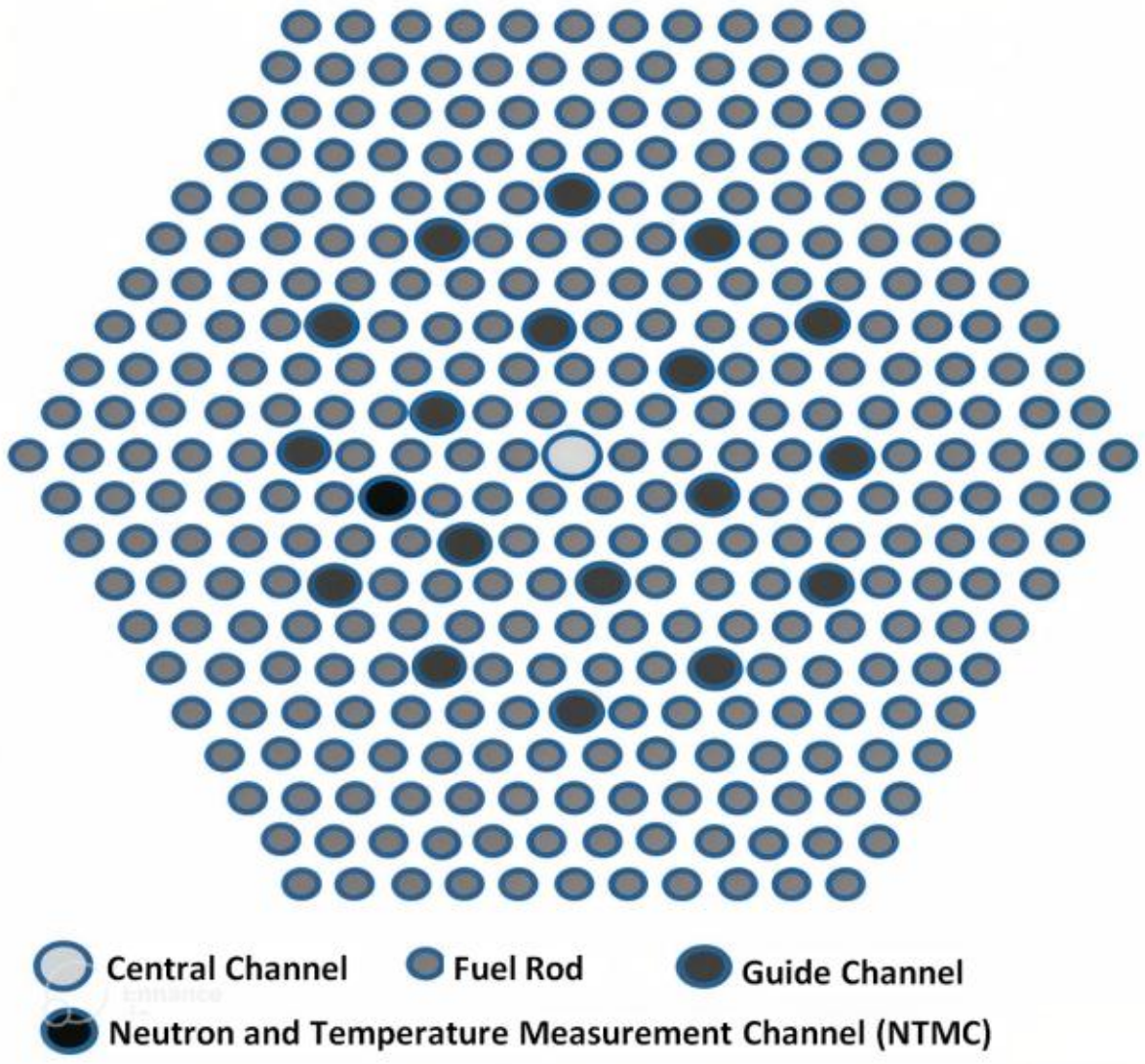

**Figure (4):** The cross-sectional view of a fuel assembly used in the Bushehr VVER-1000 reactor

The macro-body technique is used to simulate the geometric elements of the reactor core. In this simulation, four hexagonal matrices are utilized. Three of these matrices represent different types of assemblies and are arranged as 163 units within the fourth matrix, which represents the entire core. To ensure accuracy, the dimensions of all components, such as the central cavity of the fuel tablets, the gap between fuel tablets and rods, control rods, etc., are simulated to match the dimensions of the actual core precisely. Various simulation plots are shown in Figure (5).

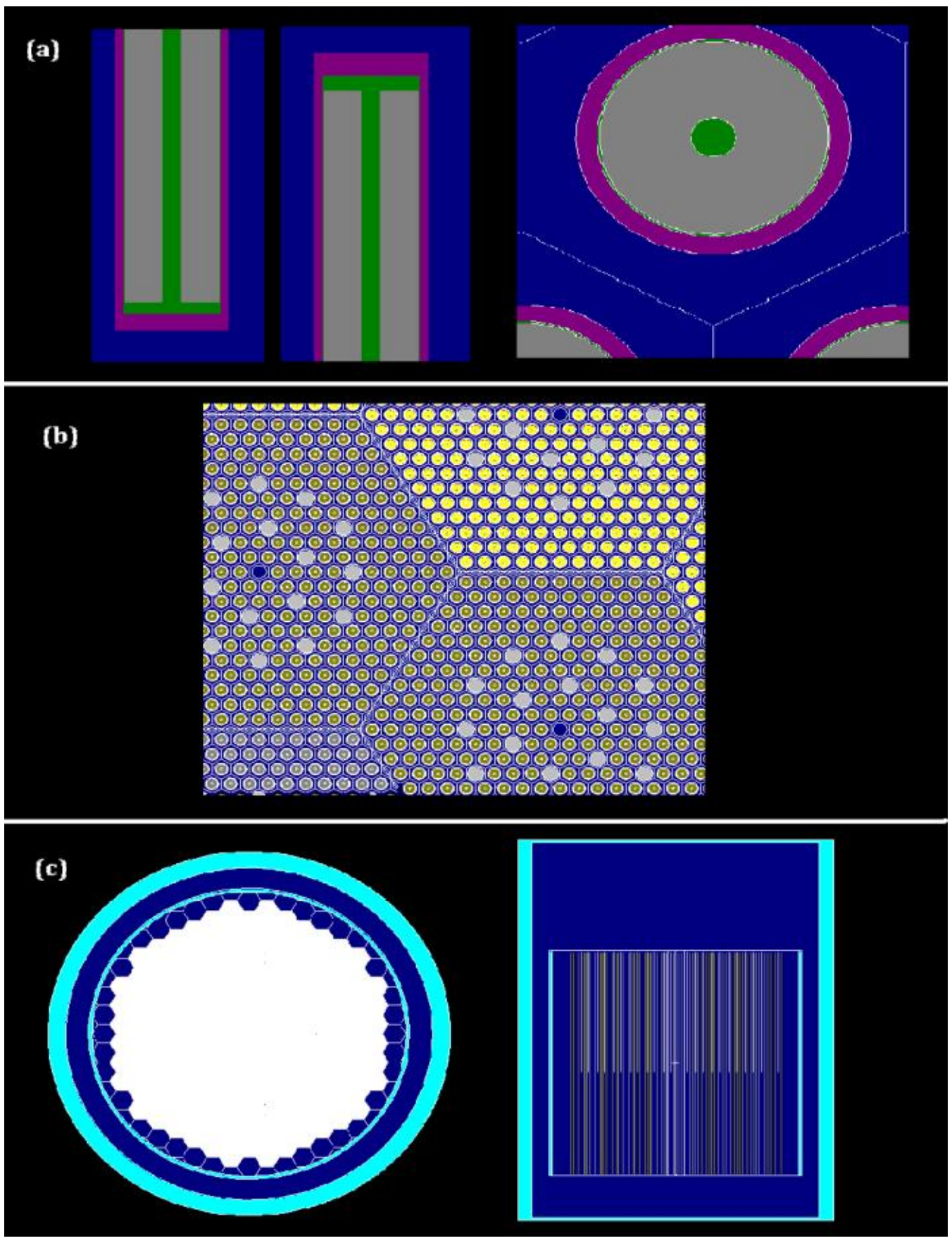

**Figure (5):** Various plots of the simulated VVER-1000 are shown. Panel (a) displays both transverse and longitudinal plots of a fuel rod. Panel (b) offers a view of the core, featuring three different enriched fuel assemblies (1.6%, 2.4%, and 3.6%) along with control rods in varying colors. Lastly, panel (c) illustrates a transverse and longitudinal division of the entire core, with the control rods inserted 177 cm (over 50%) into the core.

The calculations were performed using 100,000 neutron histories over a total of 200 cycles, which included 10 inactive cycles. The simulation was conducted under Hot Full Power (HFP) conditions, specifically focusing on the equilibrium cycle at full power of 3000 MWth. Neutron data from the ENDF70a to ENDF70k libraries were utilized, and neutrons were classified into 31 groups based on their energy levels.

In the second step, the focus was on three types of fuel assemblies in the core, each group having different fuel enrichments: 1.6%, 2.4%, and 3.6%. All calculations were separated into four groups: using standard fuel ($UO_2$), adding thorium in 1.6% enriched assemblies, adding thorium in 2.4% enriched assemblies, and adding thorium in 3.6% enriched assemblies.

The level of thorium inclusion was determined based on the initial $K_{eff}$. It was ensured that $K_{eff}$ was greater than 1 but lower than the reactivity caused by the $\beta_{eff}$ of $^{233}U$, which is lower compared to the $\beta_{eff}$ of $^{235}U$. A conservative approach was taken to enhance the practicality of the research. It is important to note that the initial $K_{eff}$ decreased when thorium was used compared to when standard fuel was utilized, which could prevent criticality. A trial-and-error method was employed to determine the percentage of thorium inclusion. The amount of thorium required for the first two fuel replacement scenarios (thorium replacement in 1.6% enriched assemblies and fuel replacement in 2.4% enriched assemblies) was determined to be 3%. Subsequently, it was discovered that 10% of $^{232}Th$ was needed for the third scenario (thorium replacement in 3.6% enriched assemblies).

The fuel cycle duration for the VVER-1000 reactor typically lasts 290 days, but the operational cycle length can be extended. Choosing a longer period for the reactor's operating cycle is considered beneficial because it allows for the evaluation of cycles longer than the standard cycle. To evaluate and compare the outcomes of different scenarios involving the use of thorium in the reactor core instead of standard fuel (uranium oxide), an operating cycle duration of 330 days has been selected for a more thorough comparison under identical conditions. Consequently, the flux, activity, isotopic concentration predictions, fuel burn-up, and conversion ratio can be determined for each period of 30, 90, 180, and 330 days.

## 2.1. Benchmark results

Key parameters, such as the multiplication factor and annual fuel burn-up, were compared with the final safety analysis report (FSAR) of the Bushehr nuclear power plant (FSAR of Bushehr NPP 2007). The results of this comparison are shown in Table (2). Additionally, the calculated neutron spectrum is also compared with the Bushehr reactor reference in Figure (6). The code also calculated a standard deviation of approximately 0.0009.

**Table (2):** Comparison of calculated parameters and real samples (FSAR of Bushehr NPP 2007)

| Parameters in full power operating reactor | Calculated value | The value obtained from the reference | Difference (%) |
| --- | --- | --- | --- |
| $K_{eff}$ | 1.00729±0.00086 | 1.00128 | 0.6 % |
| **Annual burn up (** $\frac{Mw.D}{Ton(U)}$ **)** | 45193±130 | 44480 | 3.5 % |

The discrepancy between the calculated multiplication factor and the corresponding factor in the Final Safety Analysis Report (FSAR) of the Bushehr reactor is attributed to reactivity effects. Adjustments, such as repositioning the control rods and adding boric acid to counteract the negative reactivity caused by fuel burn-up, can be made during the reactor cycle. However, it is not practical to make these adjustments midway through the cycle calculation process using the code.

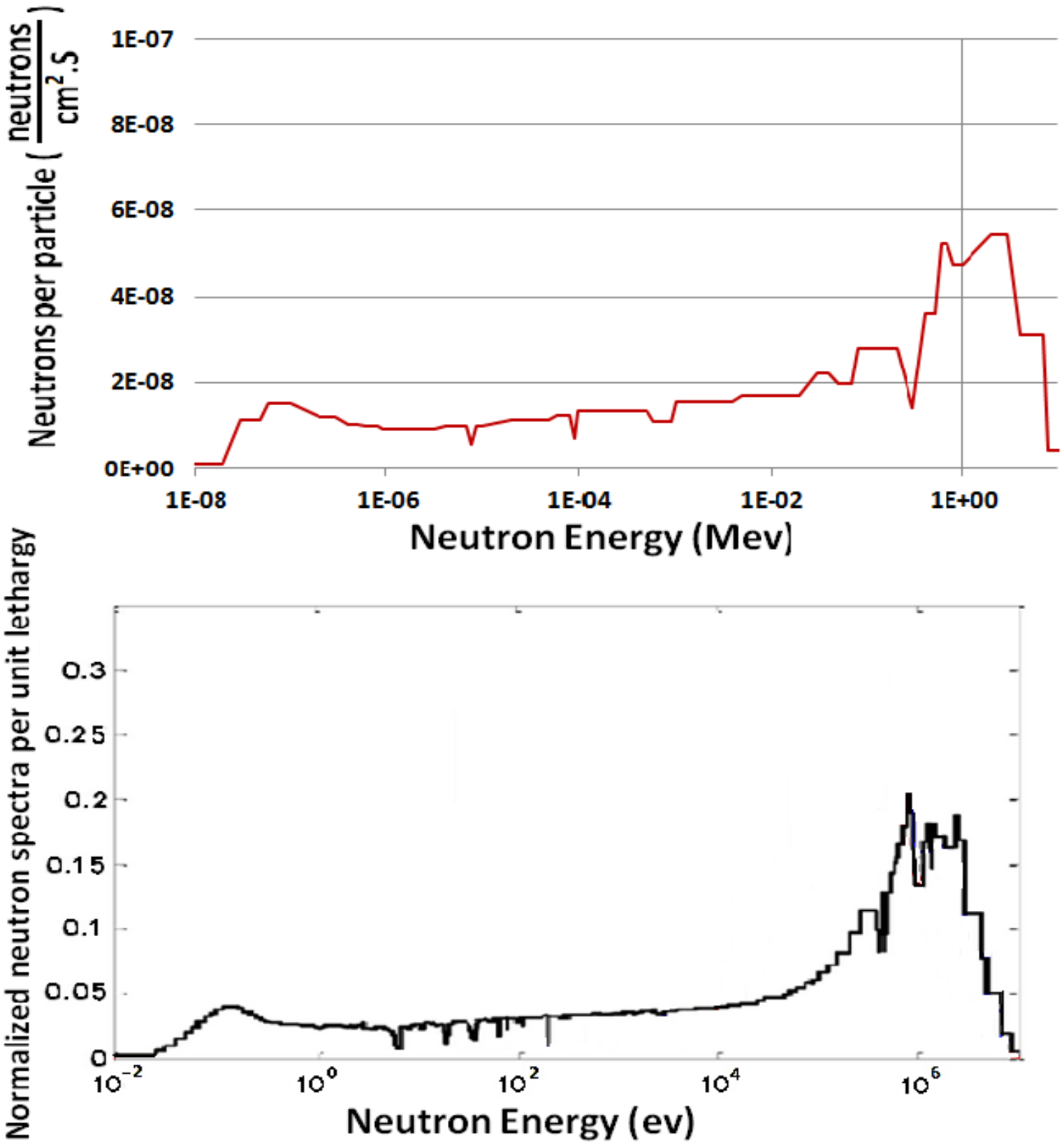

**Figure (6):** The calculated spectrum (upper diagram) and the reference spectrum (lower diagram) (Ganda et al. 2012)

# 3. Calculation and discussion

## 3.1. Core and waste activity with and without thorium utilization

The core's activity using $UO_2$ fuel over time is shown in Table (3).

**Table (3):** Time dependent activity of the three types of enriched assemblies when using $UO_2$ fuel

| Time (Day) | Activity (Ci) | | | |
|---|---|---|---|---|
| | **Assemblies 3.6%** | **Assemblies 2.4%** | **Assemblies 1.6%** | **Entire core** |
| 0 | 0 | 0 | 0 | 0 |
| 330 | 5.25E+8 | 1.639E+9 | 1.35E+9 | 3.51E+9 |

The changes in activity levels of the core compounds when using $UO_2$ fuel, as well as in each of the thorium utilization states, can be seen in Table (4). The calculations indicate that replacing thorium in the core has increased the activity. Furthermore, compared to using $UO_2$ fuel, the new fuel produces nuclear waste with higher levels of radioactivity. The changes in the activity of nuclear waste in the environment are calculated for up to two years after the end of the reactor operating cycle or an accident. The calculations of chain decays in the environment took into consideration the importance of all three particles: neutrons, gamma rays, and electrons. This comprehensive approach ensured that all reactions contributing to the generation of new isotopes were accounted for. Figure (7) shows the activity of core compounds over time, while Figure (8) displays the activity of the core nuclear waste in different states over time in the environment.

**Table (4):** Activity of Nuclear Fuel in the Reactor when using $UO_2$ Fuel and Scenarios for replacing Thorium

| Time (Day) | Activity (Ci) | | | |
|---|---|---|---|---|
| | **Adding 10% of $^{232}Th$ in 3.6% enriched assemblies** | **Adding 3% of $^{232}Th$ in 2.4% enriched assemblies** | **Adding 3% of $^{232}Th$ in 1.6% enriched assemblies** | **$UO_2$ fuel** |
| 0 | 0 | 0 | 0 | 0 |
| 330 | 3.680E+09 | 3.666E+09 | 3.542E+09 | 3.514E+09 |

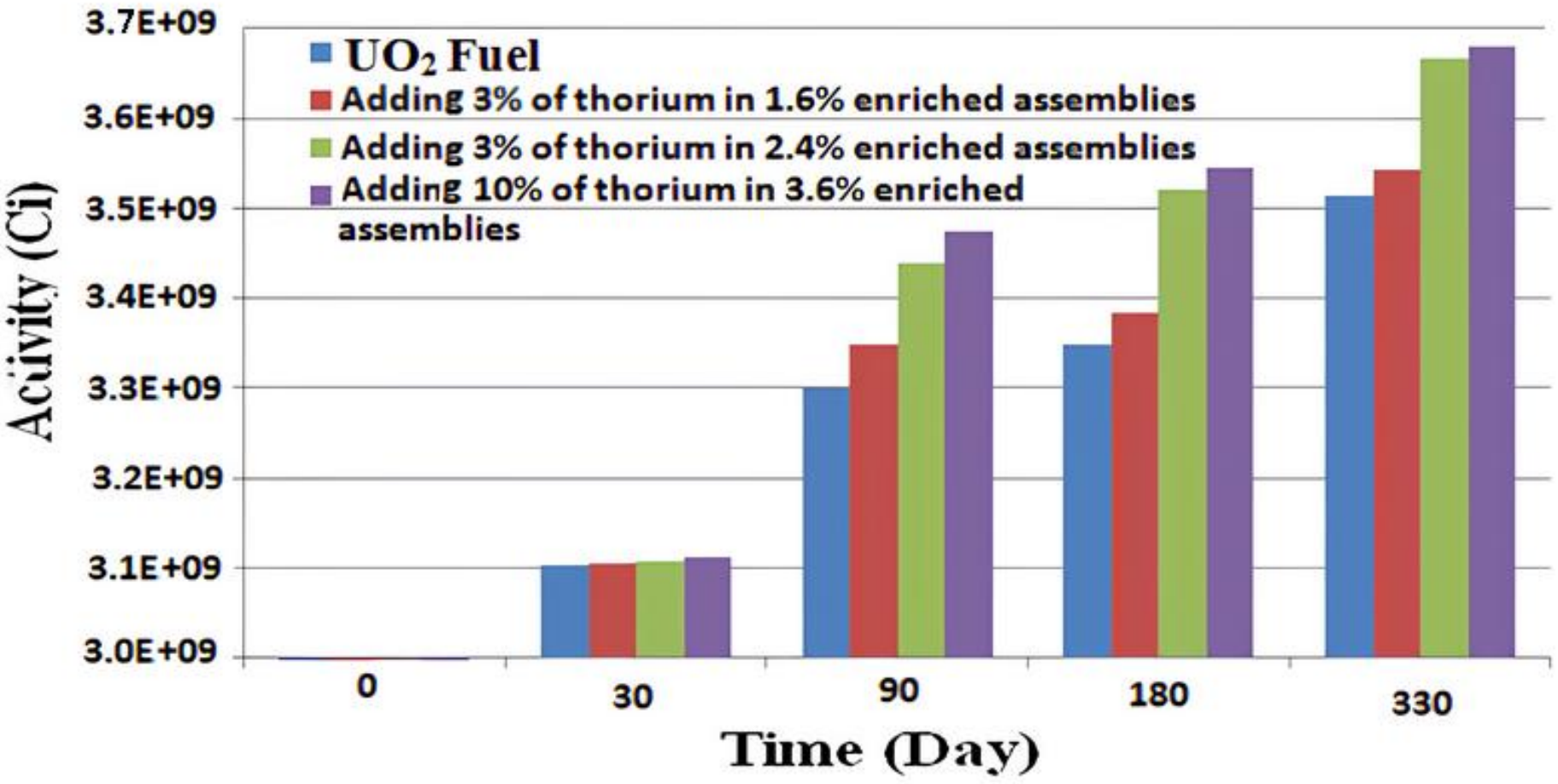

**Figure (7):** The time-dependent activity of the core containment for all scenarios

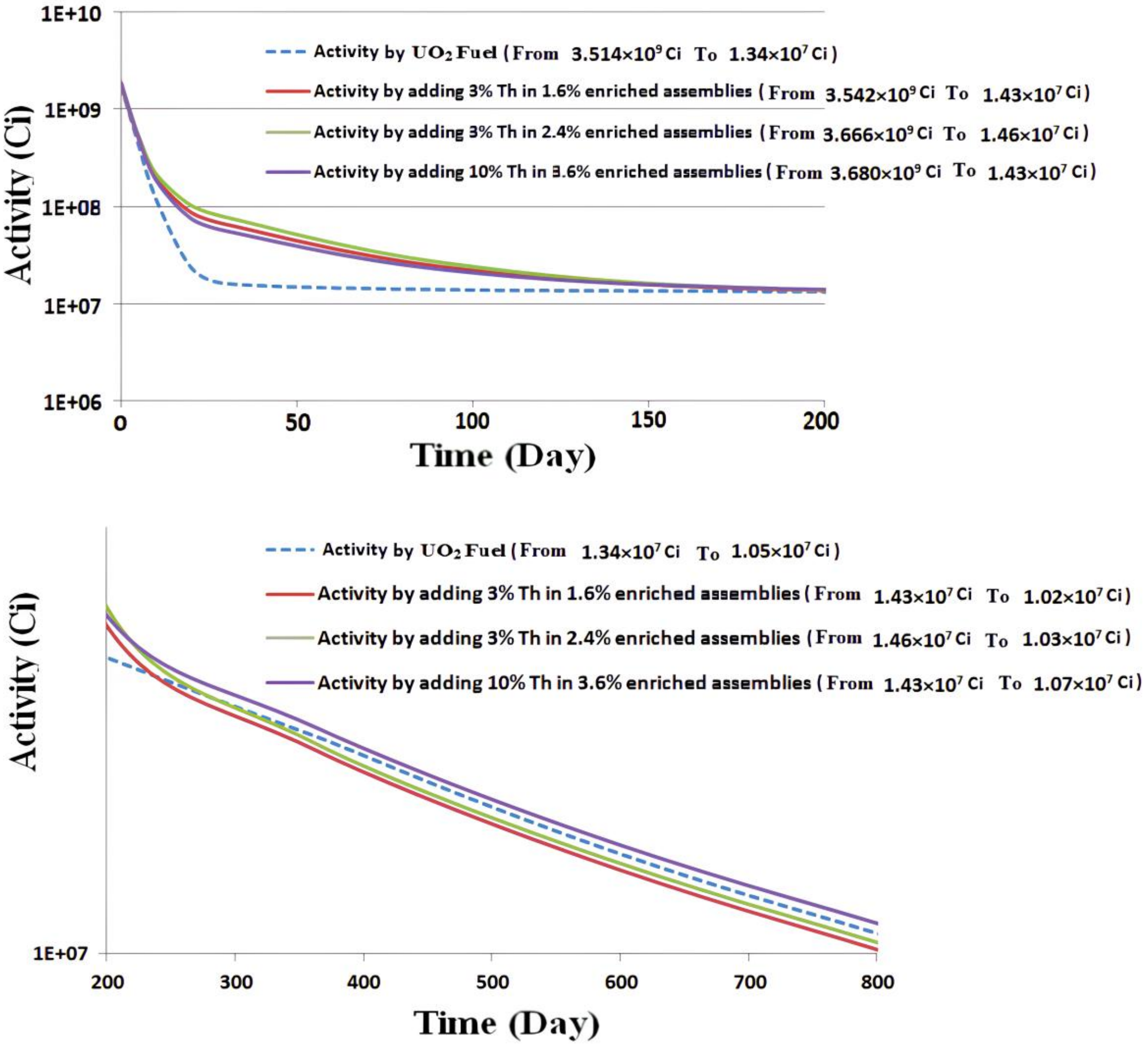

**Figure (8):** The activity of the core nuclear waste when using $UO_2$ fuel and under different scenarios involving thorium replacement (The figure is divided into two distinct time periods.)

Although the initial activity of the core compound containing $UO_2$ fuel is lower, the calculated environmental activity changes indicate that this is due to the shorter half-life, which eventually results in a decrease in activity. The results indicate that after approximately 250 days, when thorium was used in the central assemblies (i.e., 2.4% and 1.6% assemblies), the activity decreased further. However, when thorium was used in 3.6% enriched assemblies, reversed results were obtained. A small percentage of thorium in only one type of fuel assembly achieved this outcome. Changing the type of fuel used in a reactor alters the composition of radioactive waste. Activity is a crucial factor to consider when evaluating nuclear waste because it is directly linked to the waste’s half-life. Predicting the concentration of nuclear waste isotopes in response to changes in fuel type can be a valuable tool in environmental planning and beyond.

Scholars have even proposed innovative approaches for the efficient utilization of nuclear waste, such as converting it into biodiesel (Christopher Selvam et al., 2024).

### 3.2. Plutonium and Other important Actinides

Variations in the decay of key isotopes such as $^{235}U$, $^{238}U$, and $^{239}Pu$ are illustrated in Figure (9). Tables (5) to (8) show the differences in specific actinides when using uranium fuel as opposed to uranium-thorium fuel.

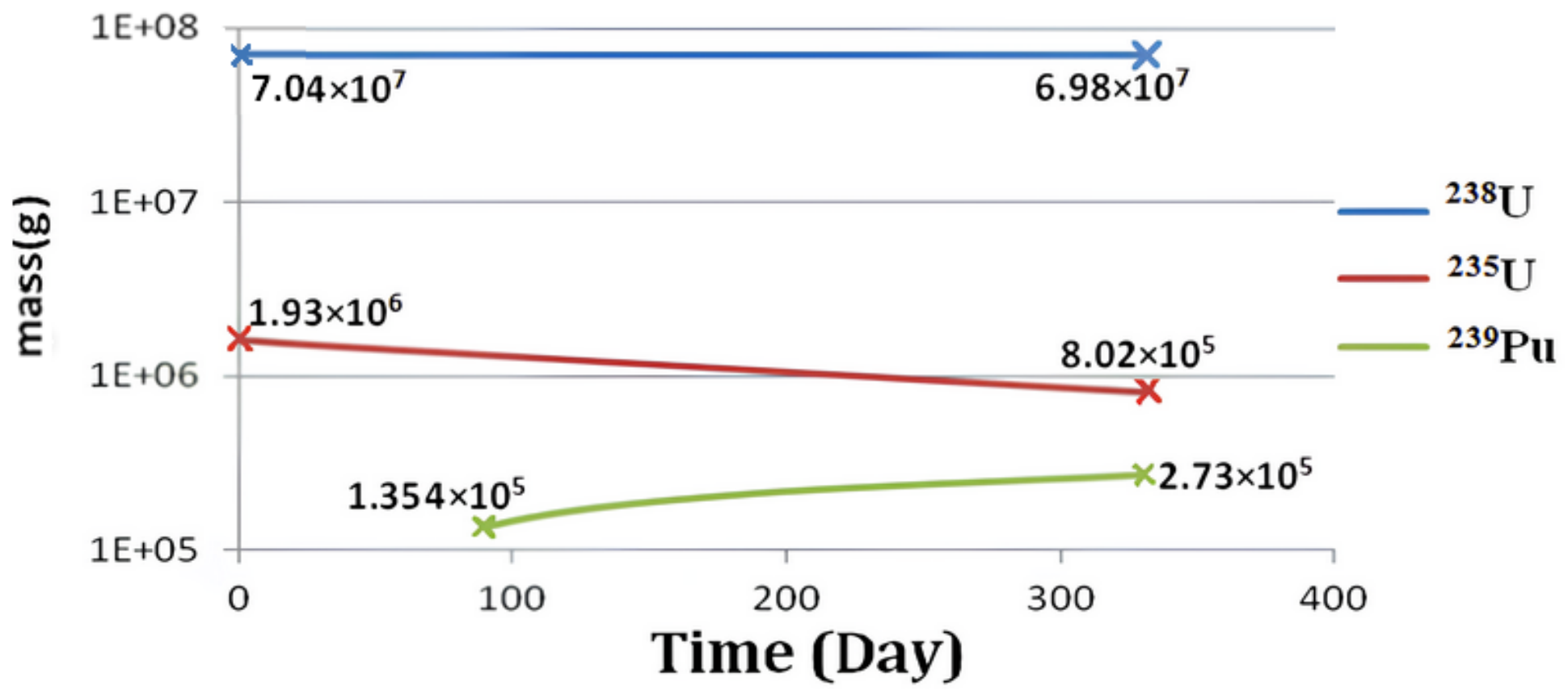

**Figure (9):** The variations in weight of significant actinides depending on the use of $UO_2$ fuel

**Table (5):** Changes in key actinides over a 330-day period of reactor operation focused on using standard fuel ($UO_2$)

| Day | Assemblies group | $^{238}U$/gr | $^{235}U$/gr | $^{233}U$/gr | $^{239}Pu$/gr | $^{232}Th$/gr | $^{10}B$/gr |
| --- | --- | --- | --- | --- | --- | --- | --- |
| 0 | Assemblies 3.6% | 1.54E+07 | 5.20E+05 | 0 | 0 | 0 | 3.07E+03 |
| | Assemblies 2.4% | 3.11E+07 | 7.56E+05 | 0 | 0 | 0 | |
| | Assemblies 1.6% | 2.40E+07 | 3.37E+05 | 0 | 0 | 0 | |
| 30 | Assemblies 3.6% | 1.54E+07 | 4.96E+05 | 0 | 9.05E+03 | 0 | 1.23E+03 |
| | Assemblies 2.4% | 3.11E+07 | 7.04E+05 | 0 | 2.46E+04 | 0 | |
| | Assemblies 1.6% | 2.40E+07 | 3.09E+05 | 0 | 1.87E+04 | 0 | |
| 90 | Assemblies 3.6% | 1.54E+07 | 4.58E+05 | 0 | 2.33E+04 | 0 | 1.63E+02 |
| | Assemblies 2.4% | 3.10E+07 | 6.12E+05 | 0 | 6.37E+04 | 0 | |
| | Assemblies 1.6% | 2,39E+07 | 2,59E+05 | 0 | 4.84E+04 | 0 | |
| 180 | Assemblies 3.6% | 1.54E+07 | 4.01E+05 | 0 | 3.85E+04 | 0 | 5.59E+00 |
| | Assemblies 2.4% | 3.09E+07 | 4.99E+05 | 0 | 9.75E+04 | 0 | |
| | Assemblies 1.6% | 2.39E+07 | 2.01E+05 | 0 | 7.20E+04 | 0 | |
| 330 | Assemblies 3.6% | 1.53E+07 | 3.22E+05 | 0 | 5.47E+04 | 0 | 1.87E-02 |
| | Assemblies 2.4% | 3.08E+07 | 3.50E+05 | 0 | 1.27E+05 | 0 | |
| | Assemblies 1.6% | 2.37E+07 | 1.30E+05 | 0 | 9.09E+04 | 0 | |

**Table (6):** Changes in key actinides over a 330-day period of reactor operation focused on replacing 3% thorium in 1.6% enriched assemblies

| Day | Assemblies group | $^{238}$U/gr | $^{235}$U/gr | $^{233}$U/gr | $^{239}$Pu/gr | $^{232}$Th/gr | $^{10}$B/gr |
|---|---|---|---|---|---|---|---|
| 0 | Assemblies 3.6% | 1.54E+07 | 5.20E+05 | 0 | 0 | 0 | 3.15E+03 |
| | Assemblies 2.4% | 3.07E+07 | 8.21E+05 | 0 | 0 | 0 | |
| | Assemblies 1.6% | 2.19E+07 | 3.38E+05 | 0 | 0 | 2.14E+06 | |
| 30 | Assemblies 3.6% | 1.54E+07 | 4.93E+05 | 0 | 1.04E+04 | 0 | 1.28E+03 |
| | Assemblies 2.4% | 3.07E+07 | 7.68E+05 | 0 | 2.41E+04 | 0 | |
| | Assemblies 1.6% | 2.19E+07 | 3.14E+05 | 1.11E+03 | 1.53E+04 | 2.14E+06 | |
| 90 | Assemblies 3.6% | 1.54E+07 | 4.47E+05 | 0 | 2.66E+04 | 0 | 1.62E+02 |
| | Assemblies 2.4% | 3.06E+07 | 6.72E+05 | 0 | 6.29E+04 | 0 | |
| | Assemblies 1.6% | 2.18E+07 | 2.69E+05 | 6.33E+03 | 4.11E+04 | 2.13E+06 | |
| 180 | Assemblies 3.6% | 1.54E+07 | 3.87E+05 | 0 | 4.23E+04 | 0 | 5.69E+00 |
| | Assemblies 2.4% | 3.05E+07 | 5.53E+05 | 0 | 9.74E+04 | 0 | |
| | Assemblies 1.6% | 2.18E+07 | 2.15E+05 | 1.47E+04 | 6.36E+04 | 2.12E+06 | |
| 330 | Assemblies 3.6% | 1.53E+07 | 3.05E+05 | 0 | 5.75E+04 | 0 | 1.75E-02 |
| | Assemblies 2.4% | 3.03E+07 | 3.93E+05 | 0 | 1.28E+05 | 0 | |
| | Assemblies 1.6% | 2.16E+07 | 1.46E+05 | 2.59E+04 | 8.33E+04 | 2.10E+06 | |

**Table (7):** Changes in key actinides over a 330-day period of reactor operation focused on replacing 3% thorium in 2.4% enriched assemblies

| Day | Assemblies group | $^{238}$U/gr | $^{235}$U/gr | $^{233}$U/gr | $^{239}$Pu/gr | $^{232}$Th/gr | $^{10}$B/gr |
|---|---|---|---|---|---|---|---|
| 0 | Assemblies 3.6% | 1.54E+07 | 5.20E+05 | 0 | 0 | 0 | 2.58E+03 |
| | Assemblies 2.4% | 2.83E+07 | 7.58E+05 | 0 | 0 | 2.80E+06 | |
| | Assemblies 1.6% | 2.40E+07 | 3.37E+05 | 0 | 0 | 0 | |
| 30 | Assemblies 3.6% | 1.54E+07 | 4.94E+05 | 0 | 9.79E+03 | 0 | 9.83E+02 |
| | Assemblies 2.4% | 2.83E+07 | 7.07E+05 | 1.59E+03 | 2.23E+04 | 2.80E+06 | |
| | Assemblies 1.6% | 2.40E+07 | 3.10E+05 | 0 | 1.83E+04 | 0 | |
| 90 | Assemblies 3.6% | 1.54E+07 | 4.54E+05 | 0 | 2.44E+04 | 0 | 1.21E+02 |
| | Assemblies 2.4% | 2.82E+07 | 6.17E+05 | 8.76E+03 | 5.84E+04 | 2.79E+06 | |
| | Assemblies 1.6% | 2.39E+07 | 2.58E+05 | 0 | 4.86E+04 | 0 | |
| 180 | Assemblies 3.6% | 1.54E+07 | 3.93E+05 | 0 | 4.07E+04 | 0 | 3.83E+00 |
| | Assemblies 2.4% | 2.81E+07 | 5.07E+05 | 2.00E+04 | 9.01E+04 | 2.77E+06 | |
| | Assemblies 1.6% | 2.39E+07 | 2.01E+05 | 0 | 7.20E+04 | 0 | |
| 330 | Assemblies 3.6% | 1.53E+07 | 3.10E+05 | 0 | 5.66E+04 | 0 | 1.08E-02 |
| | Assemblies 2.4% | 2.80E+07 | 3.62E+05 | 3.47E+04 | 1.18E+05 | 2.75E+06 | |
| | Assemblies 1.6% | 2.37E+07 | 1.31E+05 | 0 | 9.11E+04 | 0 | |

**Table (8):** Changes in key actinides over a 330-day period of reactor operation focused on replacing 10% thorium in 3.6% enriched assemblies

| Day | Assemblies group | $^{238}U$/gr | $^{235}U$/gr | $^{233}U$/gr | $^{239}Pu$/gr | $^{232}Th$/gr | $^{10}B$/gr |
|---|---|---|---|---|---|---|---|
| 0 | Assemblies 3.6% | 1.07E+07 | 5.23E+05 | 0 | 0 | 4.70E+06 | 2.86E+03 |
| | Assemblies 2.4% | 3.11E+07 | 7.56E+05 | 0 | 0 | 0 | |
| | Assemblies 1.6% | 2.40E+07 | 3.37E+05 | 0 | 0 | 0 | |
| 30 | Assemblies 3.6% | 1.07E+07 | 5.08E+05 | 9.45E+02 | 4.61E+03 | 4.69E+06 | 1.21E+03 |
| | Assemblies 2.4% | 3.11E+07 | 7.01E+05 | 0 | 2.58E+04 | 0 | |
| | Assemblies 1.6% | 2.40E+07 | 3.04E+05 | 0 | 2.18E+04 | 0 | |
| 90 | Assemblies 3.6% | 1.07E+07 | 4.81E+05 | 5.37E+03 | 1.31E+04 | 4.69E+06 | 1.92E+02 |
| | Assemblies 2.4% | 3.10E+07 | 6.06E+05 | 0 | 6.62E+04 | 0 | |
| | Assemblies 1.6% | 2.39E+07 | 2.50E+05 | 0 | 5.30E+04 | 0 | |
| 180 | Assemblies 3.6% | 1.07E+07 | 4.40E+05 | 1.32E+04 | 2.32E+04 | 4.68E+06 | 9.64E+00 |
| | Assemblies 2.4% | 3.09E+07 | 4.89E+05 | 0 | 1.01E+05 | 0 | |
| | Assemblies 1.6% | 2.38E+07 | 1.88E+05 | 0 | 7.65E+04 | 0 | |
| 330 | Assemblies 3.6% | 1.07E+07 | 3.77E+05 | 2.55E+04 | 3.53E+04 | 4.66E+06 | 4.80E-02 |
| | Assemblies 2.4% | 3.08E+07 | 3.38E+05 | 0 | 1.29E+05 | 0 | |
| | Assemblies 1.6% | 2.37E+07 | 1.16E+05 | 0 | 9.36E+04 | 0 | |

It is already known that thorium-based fuel can be efficiently used in the VVER-1000 reactor, allowing for control of the production of isotopes like $^{239}Pu$ (Korkmaz et. al 2014). When discussing the 40 percent reduction program for greenhouse gas emissions by 2030, it is crucial to acknowledge that there will inevitably be an increase in the use of nuclear energy (Alwaeli and Mannheim 2022). Figure (10) shows the time dependent changes of important isotopes. It has been determined that thorium mixed fuel exhibits better heat transfer properties compared to uranium oxide (Chroneos et. al 2023).

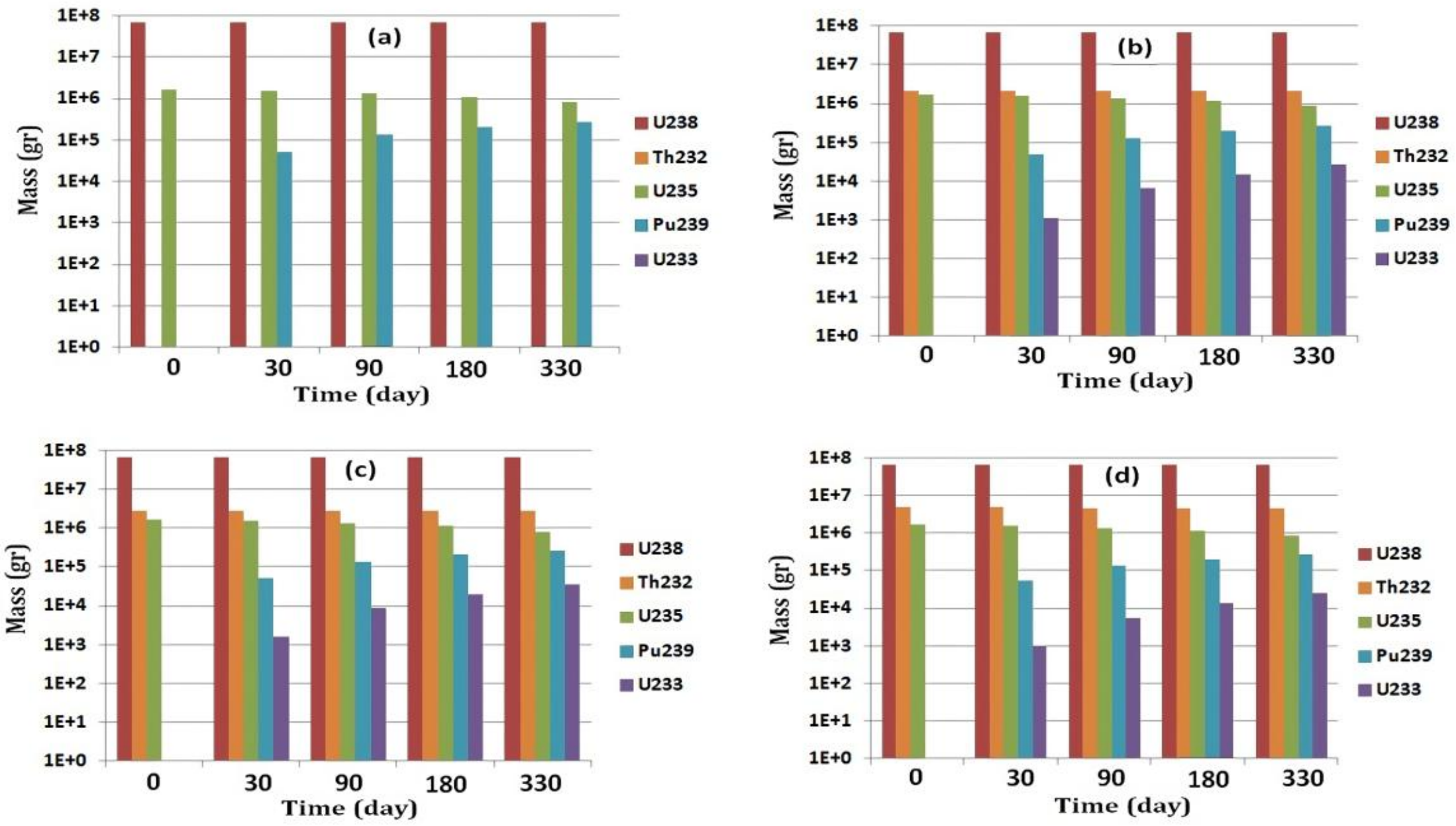

**Figure (10):** The variations in significant actinides over a period of time in a reactor under four different scenarios: (a) under normal fuel conditions, (b) when using thorium in 1.6% assemblies, (c) when using thorium in 2.4% assemblies, and (d) when using thorium in 3.6% assemblies

Figure (11) displays the changes in the toxic isotope of $^{239}Pu$ in each of the fuel change modes. The fuel change was only carried out on a small number of assemblies in one group, while the amount of $^{239}Pu$ was taken into account for the entire core.

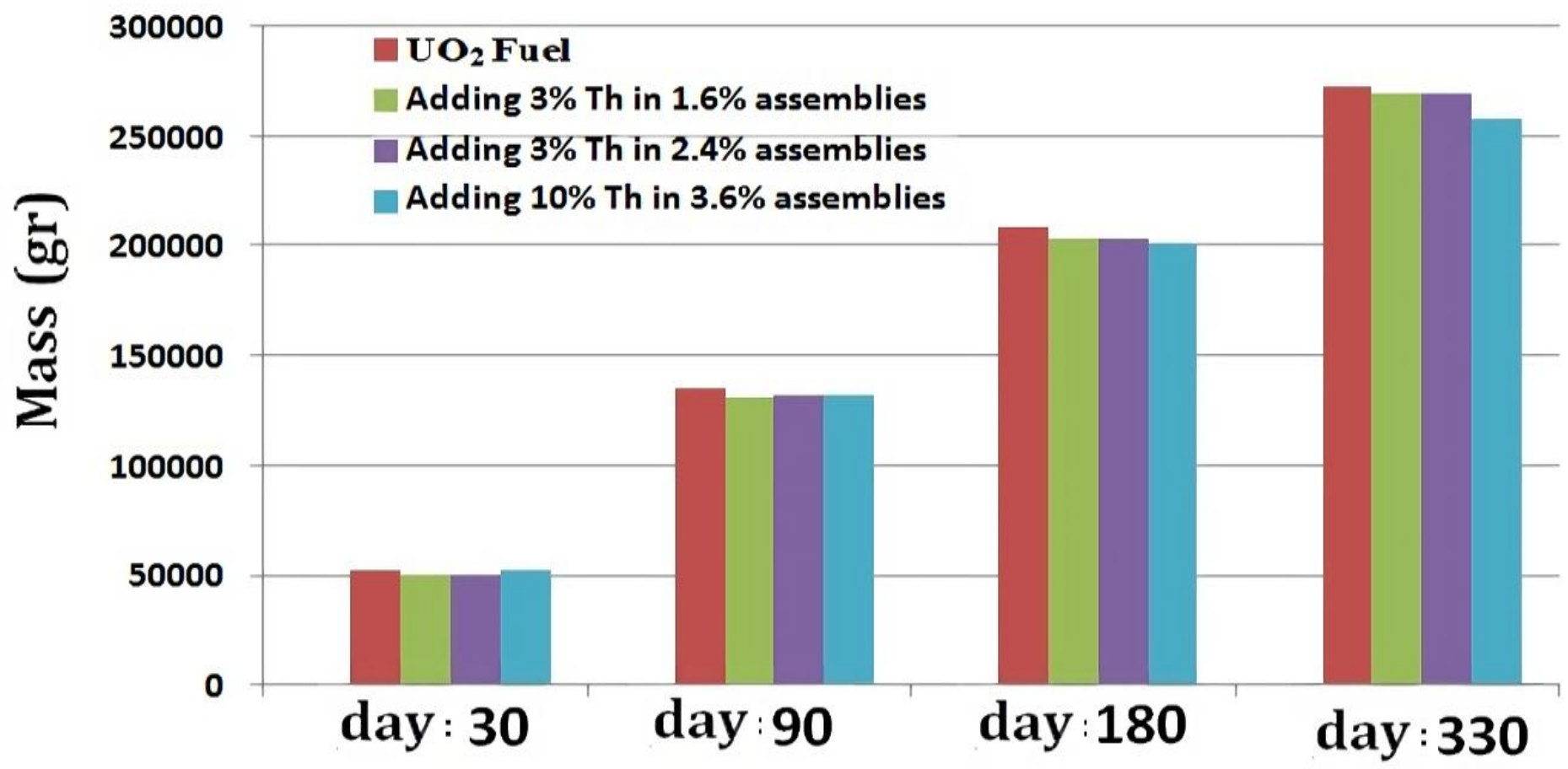

**Figure (11):** The rate of $^{239}Pu$ production throughout the entire core for each scenario

The results showed that the inclusion of $^{232}Th$ resulted in the generation of $^{233}U$ and a decrease in $^{239}Pu$ production. This phenomenon was observed both during reactor operation and at the end of the operation in nuclear waste. The production of $^{239}Pu$ was more significant in the 3.6% assemblies at the periphery. Therefore, the incorporation of thorium into these assemblies further reduced the production of $^{239}Pu$.

The results also indicate that the addition of a small amount of thorium to any type of fuel assembly resulted in a change in $^{239}Pu$ production, even in assemblies without thorium.

## 3.3. Fuel burn-up

The fuel burn-up of the VVER-1000 core during normal operation is shown over time in Table (9) for each of the enriched assemblies.

**Table (9):** fuel burn-up Calculation over time in three different assemblies using standard fuel ($UO_2$)

| Time (day) | Burn up in 3.6% enrichment assemblies (GWD/TonU) | Burn up in 2.4% enrichment assemblies (GWD/TonU) | Burn up in 1.6% enrichment assemblies (GWD/TonU) | Total core burn up (GWD/TonU) |
| --- | --- | --- | --- | --- |
| **30** | 1.275 | 1.426 | 0.945 | 3.646 |
| **90** | 3.677 | 4.247 | 3.121 | 11.045 |
| **180** | 7.05 | 8.408 | 6.551 | 22.009 |
| **330** | 12.90 | 15.25 | 12.24 | 40.39 |

The discrepancy in the calculated burn-up between tables (2) and (9) is due to the difference in time frames. The parameters in table (2) are annual, while table (9) covers a period of 330 days.

Because using thorium in each type of assembly also impacts other assemblies, the calculation results for all three types of enriched assemblies were considered in each scenario. Tables (10) to (12) display the fuel burn-up over time within the three scenarios of thorium replacement.

**Table (10):** Calculated fuel burn-up over time in each of the three enriched assemblies when replacing 3% thorium in the 1.6% enriched assemblies

| Time (day) | Burn up in 3.6% enrichment assemblies (GWD/TonU) | Burn up in 2.4% enrichment assemblies (GWD/TonU) | Burn up in 1.6% enrichment assemblies (GWD/TonU) | Total core burn up (GWD/TonU) |
| --- | --- | --- | --- | --- |
| **30** | 1.404 | 1.472 | 0.872 | 3.748 |
| **90** | 4.02 | 4.404 | 2.757 | 11.181 |
| **180** | 7.904 | 8.707 | 5.735 | 22.346 |
| **330** | 14.02 | 15.76 | 11.08 | 40.86 |

**Table (11):** Calculated fuel burn-up over time in each of the three enriched assemblies when 3% thorium was replaced in the 2.4% enriched assemblies

| Time (day) | Burn up in 3.6% enrichment assemblies (GWD/TonU) | Burn up in 2.4% enrichment assemblies (GWD/TonU) | Burn up in 1.6% enrichment assemblies (GWD/TonU) | Total core burn up (GWD/TonU) |
| --- | --- | --- | --- | --- |
| **30** | 1.295 | 1.389 | 1.031 | 3.715 |
| **90** | 3.816 | 4.130 | 3.183 | 11.129 |
| **180** | 7.391 | 8.196 | 6.609 | 22.196 |
| **330** | 13.48 | 14.94 | 12.27 | 40.69 |

**Table (12):** Calculated fuel burn-up over time in each of the three enriched assemblies when 10% thorium was replaced in the 3.6% enriched assemblies

| Time (day) | Burn up in 3.6% enrichment assemblies (GWD/TonU) | Burn up in 2.4% enrichment assemblies (GWD/TonU) | Burn up in 1.6% enrichment assemblies (GWD/TonU) | Total core burn up (GWD/TonU) |
| --- | --- | --- | --- | --- |
| **30** | 0.8052 | 1.506 | 1.198 | 3.509 |
| **90** | 2.196 | 4.478 | 3.788 | 10.462 |
| **180** | 4.509 | 8.831 | 7.664 | 21.004 |
| **330** | 9.373 | 15.91 | 13.69 | 38.973 |

The results of burn-up calculations are summarized in Table (13). These results indicate that even a small change in fuel type, from uranium to uranium-thorium; can increase the conversion ratio.

**Table (13):** Calculated fuel burn-up for standard fuel and three scenarios of adding thorium

| Cases | Calculated burn up (GWd/MTU) |
| --- | --- |
| $UO_2$ fuel | **40.39** ± 0.027 |
| **Adding 3% $^{232}Th$ in 1.6% enriched assemblies** | **40.86** ± 0.029 |
| **Adding 3% $^{232}Th$ in 2.4% enriched assemblies** | **40.69** ± 0.028 |
| **Adding 10% $^{232}Th$ in 3.6% enriched assemblies** | **38.973** ± 0.026 |

A comparison of reactor operation using uranium fuel and uranium-thorium fuel was conducted in three modes based on the stability of reactor power (3000 MWth) and the length of the reactor's operating cycle. After comparing Table (9) with Tables (10) and (11), it was determined that the addition of thorium in the two scenarios (adding thorium to 2.4% enriched assemblies and to 1.6% enriched assemblies) leads to an increase in fuel burn-up. This study has other advantages. Other researchers have concluded that it is not only feasible to incorporate MOX thorium-uranium fuel into PWRs, but it is also possible to include the entire core with these MOX assemblies (Tucker and Usman 2018). Additionally, $^{233}U$ has a lower delayed neutron fraction than $^{235}U$ (Trellue et al. 2011).

## 3.4. Conversion ratio

To calculate the conversion ratio, we consider the ratio of the fissile isotopes present at reactor startup (only $^{235}U$) to the fissile isotopes at the end of the 330-day operating cycle of the core. The results are shown in Table (14).

**Table (14):** Conversion ratio before and after replacement of thorium

| No. | Cases | Conversion ratio |
| --- | --- | --- |
| 1 | $UO_2$ fuel | 0.3310 |
| 2 | **Adding 3% $^{232}Th$ in 1.6% enriched assemblies** | 0.3370 |
| 3 | **Adding 3% $^{232}Th$ in 2.4% enriched assemblies** | 0.3623 |
| 4 | **Adding 10% $^{232}Th$ in 3.6% enriched assemblies** | 0.3416 |

This was achieved despite a decrease in the production of minor actinides. We believe that the reason for this is the higher absorption cross-section of $^{232}Th$ compared to $^{238}U$. Although the half-life of the intermediate isotope between the conversion of $^{232}Th$ to $^{233}U$ (i.e. $^{233}Pa$) was higher than that of the intermediate isotope between the conversion of $^{238}U$ to $^{239}Pu$ (i.e. $^{239}Np$), the conversion ratio whit the addition of $^{232}Th$.

### 3.5. Fuel temperature coefficient (FTC), moderator temperature coefficient (MTC) and void coefficient (VC):

Fuel is the first component to experience temperature fluctuations, resulting in its temperature reactivity coefficient (FTC) which is known as the instantaneous coefficient. In contrast, the moderator undergoes temperature changes at a later stage, leading to its temperature reactivity coefficient (MTC) which is referred to as the delay coefficient. However, except for loss of coolant accidents (LOCA), a more negative temperature reactivity coefficient is generally considered desirable.

By calculating the multiplication factor ($K_{eff}$) for fuel temperatures of 900 K and 1200 K, as well as for coolant temperatures of 300 K and 600 K, we can determine the values of FTC and MTC separately. Furthermore, changes in density are considered when calculating the moderator temperature coefficient.

$$FTC = \frac{(K_{eff})_{At\ 1200K} - (K_{eff})_{At\ 900K}}{1200K - 900K} \qquad MTC = \frac{(K_{eff})_{At\ 600K} - (K_{eff})_{At\ 300K}}{600K - 300K}$$

The Fuel Temperature Coefficient of Reactivity (FTC) and Moderator Temperature Coefficient of Reactivity (MTC) are shown in Table (15).

**Table (15):** Fuel Temperature Coefficient of Reactivity (FTC), Moderator Temperature Coefficient of Reactivity (MTC) and Total Temperature Coefficient ($\alpha_{Total}$) for standard fuel and three scenarios of thorium use

| Kind of fuel utilization | Calculated FTC (pcm/K) | Calculated MTC (pcm/K) | $\alpha_{Total}$ (pcm/K) |
| --- | --- | --- | --- |
| $UO_2$ fuel | - 2.15 | - 13.76 | - 15. 91 |
| **Adding 3% $^{232}Th$ in 1.6% enriched assemblies** | - 2.65 | - 15.94 | - 18.59 |
| **Adding 3% $^{232}Th$ in 2.4% enriched assemblies** | - 2.64 | - 15.06 | - 17.70 |
| **Adding 10% $^{232}Th$ in 3.6% enriched assemblies** | - 2.20 | - 12,68 | - 14.88 |

In all scenarios involving thorium addition, a higher absolute value was obtained for FTC. Additionally, a higher absolute value was obtained for MTC in all cases except when adding $^{232}Th$ to 3.6% enriched assemblies.

By calculating the excess reactivity ($K_{eff}$-1) for 0% and 20% voids in the coolant, the void coefficient (VC) can be determined. The results are shown in Table (16).

$$Void\ \ Coefficient = \frac{(K_{eff})_{20\%\ void} - (K_{eff})_{0\%void}}{(20\% - 0\%)void}$$

**Table (16):** Void Coefficient of Reactivity (VC) for standard operation and three scenarios of thorium use

| Kind of fuel utilization | $(K_{eff})_{20\%void}$-$(K_{eff})_{0\%void}$ | Calculated VC (pcm/void %) |
| --- | --- | --- |
| $UO_2$ fuel | - 0.01248 $\Delta$K/K= - 1248 pcm | - 62.4 pcm/void% |
| **Adding 3% $^{232}Th$ in 1.6% enriched assemblies** | - 0.01426 $\Delta$K/K= - 1426 pcm | - 71.3 pcm/void% |
| **Adding 3% $^{232}Th$ in 2.4% enriched assemblies** | - 0.01672 $\Delta$K/K= - 1672 pcm | - 83.6 pcm/void% |
| **Adding 10% $^{232}Th$ in 3.6% enriched assemblies** | - 0.01119 $\Delta$K/K= - 1119 pcm | - 55.95 pcm/void% |

The range of the standard deviation spans from 0. 073% to 0.089 %.

In all scenarios, except for thorium placement in 3.6% assemblies, a higher absolute value was obtained for VC.

MTC, FTC and VT exhibit an inverse relationship with the slope of burn-up changes.

## 4. Conclusion:

Based on the results of using uranium fuel and changing the fuel type to uranium-thorium in three different types of enriched assemblies (1.6%, 2.4%, and 3.6%), the following conclusions can be drawn:

1. The addition of Thorium-232 to fuel results in higher initial activity of atomic waste, primarily due to faster decay, which is advantageous. This advantage is particularly evident when thorium is used in the central assemblies, especially in 1.6% enriched assemblies. Different results were observed for the 3.6% enriched assemblies.

2. Production of toxic isotopes can be reduced by switching the fuel type from uranium to uranium-thorium, leading to a more favorable process in terms of health physics. The most significant change in the composition of the new nuclear waste is the decrease in $^{239}Pu$ and the increase in $^{233}U$.

3. The use of $^{232}Th$ also resulted in higher fuel burn-up in two of the three scenarios examined. However, this increase in burn-up did not occur when thorium was used in the 3.6% enriched assemblies on the periphery of the core. The highest burn-up rate was achieved when thorium was substituted in the 1.6% enriched assemblies.

4. The production of $^{233}U$ from $^{232}U$ was higher than that of $^{239}Pu$ from $^{238}U$, resulting in an increased conversion ratio in all scenarios of thorium addition to the assembly groups, especially in 2.4% enriched assemblies.

5. The findings indicated that in all scenarios, the fuel temperature coefficient (FTC) showed an increasing negative trend. In addition, the moderator coefficient of reactivity (MTC) and void coefficient (VT) exhibited higher absolute values when thorium was added, except when thorium was included in the 3.6% enriched assemblies.

In addition, the use of $^{232}Th$ in the fuel of thermal reactors, such as PWR reactors, can enhance efficiency. However, it is crucial to carefully engineer the replacement of fuel to align with specific objectives. These objectives may include decreasing the half-life of nuclear waste, reducing the amount of $^{239}Pu$, improving burn-up, increasing the conversion ratio, or a combination of these factors.

## References:

Abdelghafar Galahom, A., Salah Khaliil A., Alnassar, N. and Sonia M. Reda (2024). Discussing the possibility of using thorium-based fuels as an alternative fuel to uranium dioxide fuel for APR-1400 reactor. Progress in Nuclear Energy, Volume 417, Article 112817, https://doi.org/10.1016/j.nucengdes.2023.112817.
Search in Google Scholar

Abdelghafar Galahom, A. and Ibrahim, A. (2022). Integrated analysis to investigate the viability of using Thorium-based fuel instead of traditional fuel in CANDU reactor. Nuclear Engineering and Design, Volume 398, Article 111969, https://doi.org/10.1016/j.nucengdes.2022.111969.
Search in Google Scholar

Abdelghafar Galahom, A. (2021). Examine the possibility of increasing the plutonium incineration rate in the current operating pressurized water reactor. Progress in Nuclear Energy, Volume 142, Article 104026, https://doi.org/10.1016/j.pnucene.2021.104026.
Search in Google Scholar

Abdelghafar Galahom, A., Elazaka, A.I. and Tikhomirov G.V. (2021). Searching for managing the reactivity and increasing the fuel cycle life in the PWR by an untraditional method. Nuclear Engineering and Design, Volume 383, Article 111433, https://doi.org/10.1016/j.nucengdes.2021.111433.
Search in Google Scholar

Abdelghafar Galahom, A., Iman Sharaf (2021). Finding a suitable fuel type for the disposal of the accumulated minor actinides in the spent nuclear fuel in PWR”, Progress in Nuclear Energy, Volume 136, Article 103749, https://doi.org/10.1016/j.pnucene.2021.103749.
Search in Google Scholar

Abdelghafar Galahom, A. (2020). Investigate the possibility of burning weapon-grade plutonium using a concentric rods BS assembly of VVER-1200. Annals of Nuclear Energy, Volume 148, Article 107758, https://doi.org/10.1016/j.anucene.2020.107758.
Search in Google Scholar

Afzali, M., Athari Allaf, M., Jahanfarnia, G. and Kheradmand, M. (2022). Optimization and burn up calculations of BNPP's reactor core with the new generation fuels (TVS-2M) by artificial neural network. Progress in Nuclear Energy, Volume 150, Article 104290, https://doi.org/10.1016/j.pnucene.2022.104290.
Search in Google Scholar

Alwaeli, M. and Mannheim, V. (2022). Investigation into the Current State of Nuclear Energy and Nuclear Waste Management—A State-of-the-Art Review. Energies, Volume *15*, Issue 12, Pages 1-22, https://doi.org/10.3390/en15124275.
Search in Google Scholar

Atomic Energy Organization of Iran (2007). Final Safety Analysis Report (FSAR) for Bushehr VVER-1000 Reactor, Chapter 4, Sheet 4-32

Christopher Selvam D., Yuvarajan Devarajan and Raja T. (2024). Study on analysing the potential benefits of utilizing nuclear waste for biodiesel production, Kerntechnik, Volume 89, Pages 368-381, https://doi.org/10.1515/kern-2024-0010.
Search in Google Scholar

Chroneos, A., Goulatis, I., Daskalopulu, A. and Tsoukalas L. (2023). Thorium fuel revisited. Progress in Nuclear Energy, Volume 164, Article 104839, https://doi.org/10.1016/j.pnucene.2023.104839.
Search in Google Scholar

Elazaka, A.I., Tikhomirov, G.V., Savander, V.I., Abdel-Rahman, Mohamed A.E., Abdelghafar Galahom, A. (2021). Investigation of a new approach for regulating the reactivity and achieving economic feasibility using thorium in a blanket-seed assembly of pressurized water reactors. International Journal of Energy Research, Volume 46, Issue 5, Pages 6112-6125, https://doi.org/10.1002/er.7551.
Search in Google Scholar

Ganda, F., Arias, F.J., Vujic, J. and Greenspan, E. (2012). Self-Sustaining Thorium Boiling Water Reactors. *Sustainability*, Volume *4*, Issue 10, Pages 2472-2497, https://doi.org/10.3390/su4102472.
Search in Google Scholar

György, H., Czifrus, Sz. (2016). The utilization of thorium in Generation IV reactors. Progress in Nuclear Energy, Volume 93, Pages 306-317, https://doi.org/10.1016/j.pnucene.2016.09.007.
Search in Google Scholar

Hirschhorn J., Greenquist, I., Wysocki, A. and Capps, N. (2023). Multiphysics analysis of fuel Fragmentation, Relocation, and dispersal Susceptibility Part 2: High-Burn up Steady-State operating and fuel performance conditions. Annals of Nuclear Energy, Volume 192, Article 109952, https://doi.org/10.1016/j.anucene.2023.109952.
Search in Google Scholar

Korkmaz, M.E., Agar, O., and Büyüker, E. (2014). Burnup analysis of the VVER-1000 reactor using thorium-based fuel”, Kerntechnik, Volume 79, Pages 478-483, https://doi.org/10.3139/124.110449.
Search in Google Scholar

Miguirditchian, M., Grandjean, S., Sorel, C., Vanel, V., Delahaye, T., Pillon, S., Ramond, L., Ladirat, C., Giboire, I., Poinssot, C., et al. (2017). Advanced concepts for uranium and plutonium multi-recycling. International Nuclear Fuel Cycle Conference, Seoul, https://hal.science/hal-02418116.
Search in Google Scholar

Mohsen, M.Y.M., Abdel-Rahman, M.A.E., Omar, A., Nassar Alnassar, A., Abdelghafar Galahom, A. (2024). Searching for the viability of using thorium-based accidenttolerant fuel for VVER-1200. Nuclear Engineering and Technology, Volume 56, Issue 1, Pages 167-179, https://doi.org/10.1016/j.net.2023.09.021.
Search in Google Scholar

Slovic, P., Flynn, J.H. and Layman, M. (1991), Perceived Risk, Trust, and the Politics of Nuclear Waste. Science, Volume 254, Issue 5038, Pages 1603-1607, https://www.science.org/doi/10.1126/science.254.5038.1603.
Search in Google Scholar

Smith, J., Marks, N., and Irwin, T. (2023). The risks of radioactive wastewater release. Science, Volume 382, Issue 6666, Pages 31-33 , https://www.science.org/doi/10.1126/science.adi5446.
Search in Google Scholar

Tochaikul, G., Archara Phattanasub, A., Khemkham, P., Saengthamthawee, K. and Danthanavat, N., (2022). Radioactive waste treatment technology: a review. Kerntechnik, Volume 87, Pages 208-225, https://doi.org/10.1515/kern-2021-1029.
Search in Google Scholar

Trellue, H.R., Bathke, C.G. and Sadasivan, P. (2011). Neurotics and material attractiveness for PWR thorium systems using Monte carol techniques. Progress in Nuclear Energy, Volume 53, Issue 6, Pages 698-707, https://doi.org/10.1016/j.pnucene.2011.04.007.
Search in Google Scholar

Tucker, L.P. and Usman, S. (2018) “Thorium-based mixed oxide fuel in a pressurized water reactor: A burnup analysis with MCNP”, Annals of Nuclear Energy, Volume 111, Pages 163-175 https://doi.org/10.1016/j.anucene.2017.08.057.
Search in Google Scholar

Uguru, E.H., Abdul Sani, S.F., Khandaker, M.U., Rabir, M.H., Karim, J.A., Onah, D.U. and Bradley, D.A. (2021). Burn-up calculation of the neutronic and safety parameters of thorium-uranium mixed oxide fuel cycle in a Westinghouse small modular reactor. International Journal of Energy Research”, Volume 45, Issue 8, Pages 12013-12028, https://doi.org/10.1002/er.6000.
Search in Google Scholar